\documentclass[superscriptaddress, preprint, amsmath, amssymb, aps, physrev]{revtex4-2}

\usepackage{float}
\usepackage[english]{babel} 
\usepackage{subcaption} 
\DeclareUnicodeCharacter{2212}{\ensuremath{-}}
\usepackage{booktabs}  
\usepackage{siunitx}   
\usepackage{amsmath}
\usepackage{mhchem}
\usepackage[utf8]{inputenc}
\usepackage{graphicx}
\usepackage{multirow}

\newcommand{\Tc}{\ensuremath{T_\mathrm{C}}}

\begin{document}
\title{Using machine learning to determine the effect of long-range electrostatics on the ferroelectric transition in \ce{BaTiO3}}
\author{Mohamed Abdelilah Fadla}
\email{m.fadla@qub.ac.uk}
\affiliation{Centre for Quantum Materials and Technologies, School of Mathematics and Physics, Queen's University Belfast, University Road, Belfast BT7 1NN, UK}

\author{Miryam Arredondo}
\affiliation{Centre for Quantum Materials and Technologies, School of Mathematics and Physics, Queen's University Belfast, University Road, Belfast BT7 1NN, UK}
\author{David M. Wilkins }
\affiliation{Centre for Quantum Materials and Technologies, School of Mathematics and Physics, Queen's University Belfast, University Road, Belfast BT7 1NN, UK}
\author{Gareth A. Tribello}

\affiliation{Centre for Quantum Materials and Technologies, School of Mathematics and Physics, Queen's University Belfast, University Road, Belfast BT7 1NN, UK}

\begin{abstract}
A series of machine learning interatomic potentials (MLIPs) were trained by calculating energies, forces and stresses for \ce{BaTiO3} configurations using density functional theory calculations and the PBEsol functional. These potentials have different effective interaction radii and some also include an explicit description of the electrostatic interaction. Metadynamics calculations performed using these potentials reveal that the transition temperature between the tetragonal and cubic phases of this material depends on the choice of potential. In particular, the shortest-ranged potentials without explicit electrostatics predict a \Tc~ value that is approximately 55 K lower than that predicted by longer ranged potentials. This result is surprising as the short range potentials appear to reproduce the energies and forces in small simulation cells very accurately. However, strong needle-like correlations, which cause the dipoles to align in end-to-end chains, persist well into the cubic phase in all our simulations. These correlations introduce significant finite size effects for the value of \Tc. Most critically, however, potentials that do not include the electrostatic interaction explicitly, and that therefore underestimate \Tc, do so because the energy associated with breaking these chains is underestimated.      
\end{abstract}

\maketitle
\newpage
\section{Introduction}
Ferroelectric materials are characterised by a spontaneous polarisation that can be switched by an external electric field.~\cite{jona1962ferroelectric,cochran1960crystal} These materials have been increasingly studied for a wide range of next-generation technologies, including energy conversion, catalysis and neuromorphic computing.~\cite{scott2007applications,setter2006ferroelectric,muralt2000ferroelectric,acosta2017batio3,jain2022recent} 
For all of these applications, the control of the phases and domains in the ferroelectric materials is essential for unlocking the full potential of the technology. 

The behaviour of ferroelectric materials is governed by the interplay between short-range interatomic interactions, long-range electrostatics and, in most cases, polarisation–strain coupling, which determine phase stability and domain formation. Atomistic simulations have proven to be a critical tool for understanding the behaviour of these materials. In particular, density-functional theory (DFT) has complemented experimental efforts by providing microscopic insight into the emergence of macroscopic polarisation and the relative stability of competing ferroelectric phases. This technique has proven useful because DFT offers an accurate description of the nature of the phase transitions at 0 K.~\cite{cohen1990lattice,cohen1992origin,ghosez1998ab,ghosez1999lattice} 

Studying finite-temperature transitions using DFT is computationally demanding because large cells and long simulation times are required. To overcome these challenges, effective Hamiltonians and Monte Carlo or molecular dynamics (MD) simulations have been widely employed. These approaches allow one to investigate these systems at high computational efficiency but with lower accuracy compared to DFT simulation. ~\cite{zhong1994phase,zhong1995first,tinte2003quantitative,qi2016atomistic,vielma2013shell,zhang2023structural,mayer2022improved} Machine learning interatomic potentials (MLIPs) offer an alternative to these methods. Such potentials can be trained to reproduce the DFT energies and forces at a fraction of the computational cost.~\cite{behler2007generalized,bartok2010gaussian,drautz2019atomic,batzner20223,batatia2022mace,deringer2019machine,unke2021machine}  Recently, Gigli \emph{et al.} showed how such methods can be used to study the tetragonal to cubic transition in \ce{BaTiO3}.~\cite{gigli2022thermodynamics,gigli2024modeling} Their work showed that the location of the phase boundary strongly depends on the size of the system but also that the r$^2$SCAN functional ~\cite{furness2020accurate} underestimates the experimental Curie temperature of 393~K~\cite{merz1949electric,jona1962ferroelectric} by 139~K even when the simulated system has a size at which these finite size effects are negligible.

Gigli \emph{et al.} argued that the system size effect occurs because of strong correlations between local dipoles that are present even when the system is in the cubic phase.~\cite{gigli2024modeling,comes1968chain}  The fact that Gigli \emph{et al.} were able to observe these correlations was remarkable as their ML potential was strictly local.~\cite{gigli2022thermodynamics, gigli2024modeling} Chen \emph{et al.} suggested that the absence of explicit long-range electrostatic interactions in local MLIPs may introduce systematic errors. ~\cite{chen2026long,grisafi2019incorporating,ko2021fourth,huguenin2023physics,ji2025machine,yu2025role} They, therefore, trained a MACE model that incorporated a latent Ewald summation (LES) ~\cite{cheng2025latent,kim2025universal} using the PBEsol functional ~\cite{perdew2008restoring} and found a Curie temperature of 297~K, which is 43~K higher than that found by Gigli \emph{et al.}~\cite{gigli2024modeling}. However, Chen \emph{et al.}~\cite{chen2026long} determined this temperature from continuous heating simulations, so they may have overestimated \Tc\ because of superheating (see SI). They did not use the more accurate metadynamics technique ~\cite{barducci2008well} that Gigli \emph{et al.} employed~\cite{gigli2024modeling}.

In this work, we have employed the well-tempered metadynamics (WT-MetaD) protocol of Gigli et al.~\cite{gigli2024modeling} to study the phase transition temperature for a series of ML models some of which include the electrostatic interaction explicitly. Unlike previous studies, we vary the effective interaction radius and the explicit electrostatics independently, while keeping the DFT training data and the sampling protocol fixed. We can thus systematically study how the description of the atomic environments affects the value of \Tc. In sections \ref{sec:sixmodels} and  \ref{sec:finitesize} we show that the Curie temperature depends strongly on the potential even though all of the potentials, whose training is discussed in section \ref{sec:mlip}, were fitted to the PBEsol functional. We find that including an explicit description of the electrostatic interaction can have a particularly dramatic effect on \Tc.  When an explicit description of the electrostatic interaction is added to a potential with an effective interaction radius of 4.5 \AA, the value of \Tc\ increases by 42~K. In other words, excluding the long range interactions from the potential has an effect on the phase transition temperature that is similar to the finite size effect that was observed by Gigli et al.~\cite{gigli2024modeling} In section \ref{sec:frozen} we show that these discrepancies occur as short-ranged potentials are unable to reproduce the energetics of configurations in which chains of parallel dipoles are broken.

\section{Methods}\label{sec:methods}
\subsection{DFT reference data and training set construction}\label{sec:dft}

All electronic structure calculations were performed with the Vienna Ab initio Simulation Package (VASP) using projector augmented-waves (PAW). \cite{kresse1993ab,kresse1996efficient,kresse1996efficiency,blochl1994projector,kresse1999ultrasoft} Exchange and correlation were described using the PBEsol functional ~\cite{perdew2008restoring} for training data. The PBE ~\cite{perdew1996generalized} and SCAN~\cite{sun2015strongly}  functionals were used for additional structural benchmarking. PBE based PAW potentials were used, with the following valence configurations: Ba: [$5s^25p^66s^2$], Ti: [$3s^23p^63d^24s^2$], O: [$2s^22p^4$]. A high plane-wave basis set cutoff energy of 700 eV was used throughout to ensure converged stresses in variable-cell calculations. A $\Gamma$ centred mesh of $8\times8\times8$ k-points was used for the five-atom primitive cells. The initial structures were fully relaxed with a convergence criteria of $10^{-7}$~eV for energy and 0.01~eV/~\AA\ for residual forces. 

Reference configurations were generated by performing on-the-fly active learning AIMD calculations as implemented in VASP.~\cite{jinnouchi2019fly,jinnouchi2019phase} The initial threshold for Bayesian uncertainty in atomic forces was set to 0.01~eV/Å. Temperature and pressure were controlled using Langevin dynamics within the NpT ensemble at zero pressure. All four polymorphs (rhombohedral, orthorhombic, tetragonal and cubic) were separately heated from 50--500~K in 50~K steps, each lasting 60 ps (30,000 steps $\times$ 2 fs ) per temperature.  More configurations, up to 600 K, were included for the cubic phase.  

To better sample longer-wavelength modes and additional periodic length scales, we used 3$\times$3$\times$3 (135 atoms) as well as $4\times4\times4$ (320 atoms) supercells.  The reciprocal space sampling was converged to below 0.01 meV/atom.  2$\times$2$\times$2 and 3 $\times$3$\times$3 k-point meshes were employed for 4$\times$4$\times$4 and 3$\times$3$\times$3 supercells, respectively. Both supercell meshes correspond to at least the converged 8$\times$8$\times$8 sampling of the primitive cell.

In total, 2079 configurations were selected (1662 training, 207 validation and 210 test) through the active learning protocol. The test set includes 182 configurations from 3×3×3 cells and 28 from 4×4×4 cells. The corresponding DFT reference data validation details including k-point convergence and other calculation parameters are described in the supplemental material and the data repository.

\subsection{Machine-learned interatomic potentials}\label{sec:mlip}

The labelled data from Sec.~\ref{sec:dft} were fitted with MACE~\cite{batatia2022mace}  (v0.3.16, including commit e333ae6, which corrects the strain coupling). MACE builds equivariant, many-body descriptions of each atom's environment, with message passing.  The anharmonic octahedral distortions in \ce{BaTiO3} are many-body, so it is plausible that a richer descriptor can represent them more accurately. All models were trained from scratch, and isolated-atom reference energies were computed using the same PBEsol settings.

To accurately capture the effect of local atomic effective interaction radius as well as the explicit electrostatics, we employed a grid of six models with different effective interaction radii. The effective interaction radius (often called the receptive field), i.e. the largest distance over which structural information can propagate is approximately $r_{cut}$ × $n_{L}$, where $r_{cut}$ is the cutoff radius and $n_{L}$ is the number of message-passing layers. We trained three potentials with ($r_{cut}$, $n_{L}$) = (4.5 Å, 1), (4.5 Å, 2) and (6.0 Å, 2), giving effective interaction radii of 4.5, 9.0 and 12.0 Å. 

Three further potentials that used the same $r_{cut}$ and $n_{L}$ values and the recently proposed latent Ewald summation (LES) framework ~\cite{cheng2025latent,kim2025universal} were also trained. In LES each atom carries a latent charge which is predicted from its local environment. The electrostatic energy of these charges is computed using a Ewald sum without reference charges or Born effective charges.~\cite{king2025machine} We note that for MACE-LES models, the effective interaction radius only describes the local part of the potential as the LES part has infinite range. 

All six models share identical hyperparameters apart from $r_{cut}$, $n_{L}$ and the presence or absence of LES. Training scripts and models are available in the data repository.

\subsection{Model validation}\label{sec:validation}

All models were evaluated against reference data as well as physical properties that were not used for training.

First, mean absolute errors (MAEs) in energies, atomic forces and stress were computed against test reference data from Sec.~\ref{sec:dft}.  In Table~\ref{tab:mae} we report MAEs for 3 × 3 × 3 and 4 × 4 × 4 supercells. We note that these errors measure interpolation accuracy because test configurations were drawn from the same AIMD trajectories used for training. We assessed the transferability to other physical properties separately by employing the tests described below.

The dipole reversal energy was computed by using the structures that were employed in Ref. ~\cite{gigli2022thermodynamics}. This energy was computed in $2\times2\times2$ supercells with lattice parameters fixed to 8 Å. All Ti atoms were displaced by 0.077 Å from their ideal site along the [111] direction (0.175 Å from its O$_6$ cage centre). Then one single Ti was displaced by 0.35 Å through the centre of its O$_6$ cage, from 0.175 Å on one side to 0.175 Å on the other.  This displacement reversed its local dipole and kept all the other atoms fixed~\cite{gigli2022thermodynamics}. The energy was computed with each model and compared against energies obtained from a PBEsol calculation that used the same settings as in Sec.~\ref{sec:dft}. Structure files are available in the data repository.

Frozen polarisation patterns were used to test the long-range part of the models. We used the same lattice parameter ($a = 4.00$~\AA) as for the dipole reversal energy test. All Ti atoms were displaced by $\pm u$ ($u = 0.01$~\AA) along $z$, while keeping other atoms fixed; this small amplitude keeps the patterns in the harmonic regime. We built three configurations with different patterns: C$_n$, B$_n$ and A, where $n$ is the period of the wave in unit cells ($n = 2, 4, 8, 16$; blocks of $n/2$ cells). C$_n =$ longitudinal wave along the displacement ($1\times1\times n$ cell), B$_n =$ transverse perpendicular to it ($n\times1\times1$ cell) and A = uniform displacement ($1\times1\times1$). The energy difference relative to A is then computed per formula unit. The DFT energies were computed using the same settings as in Sec.~\ref{sec:dft} and $\Gamma$-centred $8/n_i$ k-point meshes (equivalent to $8\times8\times8$ in the primitive cell). Structure files are given in the data repository.

\subsection{Enhanced sampling and collective variable}\label{sec:cv}

The ferroelectric-paraelectric transition in \ce{BaTiO3} is first order so the free energy barrier grows with system size. In large cells, phase transitions are therefore rare on accessible time scales and heating or cooling MD simulations show strong hysteresis. In the present work we therefore employed well-tempered metadynamics (WT-MetaD) ~\cite{barducci2008well,bussi2020using} to investigate the relative stability of these phases.

The cell parameters (a, b, c, $\alpha$, $\beta$, $\gamma$) are commonly used to qualitatively identify the phase transitions. Cell distortions, however, are insufficient as collective variables for phase transitions.\cite{gigli2022thermodynamics} Polarisation, on the other hand, has been used as an effective way to characterise the ferroelectric order. In other words, monitoring Ti displacements is an effective approach for distinguishing between different phases and for building physically inspired order parameters. Following Gigli et al.~\cite{gigli2024modeling,gigli2024modeling_data} we thus used a polarisation proxy as the collective variable (CV, hereafter P) to represent the configurational ensemble. $P$ was then employed to compute the biasing forces. 

For each Ti atom, a local dipole $\mathbf{p}_i$ was defined from the l = 1 spherical-expansion coefficients of the oxygen density ~\cite{willatt2019atom,musil2021efficient} within a 3.0 Å cutoff around the Ti.  Each oxygen atom's density was represented using smooth Gaussians with a width of 0.5 Å. The CV is the modulus of the sum of these dipoles 
\begin{equation}
  P = \Bigl|\, \sum_{i \in \mathrm{Ti}} \mathbf{p}_i \Bigr|.
  \label{eq:cv}
\end{equation}
The CV was implemented using the SphericalExpansion calculator of featomic, packaged as a metatomic~\cite{bigi2026metatensor} model and evaluated using PLUMED.~\cite{bonomi2009plumed,tribello2014plumed,plumed2019promoting}  The corresponding CV model and a detailed description are provided in the data repository.

Metadynamics simulations combined i-PI,~\cite{kapil2019pi,litman2024pi} MACE, METATOMIC and PLUMED. i-PI integrated the equations of motion and was coupled to the MACE models through its Python driver \cite{hjorth2017atomic} and to PLUMED for the bias. The simulations were performed in the NST ensemble at an external pressure of 1 atm, allowing full (anisotropic) fluctuations of the cell.  Cell dynamics evolved under an anisotropic barostat (time constant 1 ps) whose degrees of freedom were thermostatted by a generalised Langevin equation (GLE).~\cite{ceriotti2010colored} The stochastic velocity-rescaling thermostat ~\cite{bussi2007canonical} was used for atoms with a time constant of 20~fs. A multiple-time-stepping scheme was employed in which the MLIP forces were integrated with a 2 fs time step, while the metadynamics bias was applied every 20 fs.  Gaussians of height 0.5 kJ\,mol$^{-1}$ and width $\sigma$ = 0.15 were deposited every 100 fs, with a bias factor of 20. The bias was stored on a grid spanning 0 $\leq$ P $\leq$ 12 with 500 bins.

Simulations were performed in $6\times6\times 6$, $8\times8\times8$, $10\times10\times10$ and $12\times12\times12$ supercells (1080–8640 atoms) for more than 1 ns per temperature.  Each simulation was started from the cubic structure.  Two independent replicas were run per state point, and four when the 4.5 Å and 9 Å + LES models were used to study the $6\times6\times6$ supercell. The first 1000 frames (20 ps) from each simulation were discarded from the analysis as equilibration.

\subsection{Free-energy reconstruction and uncertainty quantification}\label{sec:fes}

The unbiased distribution was recovered by weighting each frame using 
\begin{equation}
  w(t) = \exp\!\bigl\{ \beta \bigl[ V\bigl(P(t), t\bigr) - c(t) \bigr] \bigr\},
  \label{eq:weights}
\end{equation} where $V$ is the bias and $c(t)$ is a time-dependent offset that is estimated using the iterative trajectory reweighting (ITRE) method.~\cite{giberti2020iterative} Free-energy profiles were computed from the reweighted histograms as follows: 
\begin{equation}
  F(P) = -k_\mathrm{B} T \ln p(P).
  \label{eq:fes}
\end{equation}
Phase assignment was done with one shared PAMM model ~\cite{gasparotto2018recognizing} that was fitted on the lowest and highest temperatures of each set per size and potential. The definitions of the basins are therefore identical at all temperatures and every frame gets a probability of belonging to the cubic basin and to the tetragonal basin.
From the reweighted populations ($p_\mathrm{T}$  and  $p_\mathrm{C}$) we computed the chemical potential difference using the following equation, 
\begin{equation}
  \Delta\mu(T) = \mu_\mathrm{C} - \mu_\mathrm{T}
  = \frac{k_\mathrm{B} T}{N_\mathrm{fu}} \ln\frac{p_\mathrm{T}}{p_\mathrm{C}},
  \qquad N_\mathrm{fu} = L^3.
  \label{eq:dmu}
\end{equation} 
Each trajectory was divided into four blocks, and \Tc\ was computed separately for every block. The reported uncertainty is the standard deviation of the single-block \Tc\ values over all blocks and replicas. This estimate is larger than both the standard error between independent replicas and the pooled block error and is therefore conservative.

\subsection{Dipole correlations}\label{sec:dipcorr}

For each Ti atom, a local dipole p was defined using the same descriptor as the CV. Only the $z$ component of its direction, $u_i = p_{z,i}/|\mathbf{p}_i|$, was used in the calculation of the correlation function. The correlation $\delta_{zz}(d)$ was computed as in Ref. \cite{gigli2024modeling} (Eq. 5), but with the box average $\bar{u}$ of $u_i$ in each frame subtracted from every $u_i$ before correlating (connected correlation), and normalised so that $\delta_{zz}(0) = 1$. The correlation is evaluated for separations d along z (longitudinal, parallel to the dipole component) and along y (transverse). 

Correlations were computed from metadynamics trajectories at temperatures above the \Tc\ for each corresponding model and supercell. Frames were reweighted with their ITRE weights and multiplied by the PAMM probability of belonging to the cubic basin, so that only the paraelectric phase contributes.  Errors are standard errors over four blocks per trajectory, pooled over replicas.

The connected correlation sums to zero by construction and is thus often smaller than the raw correlation, which may retain the net polarisation of the frame.  

\newpage
\section{Results and Discussion}\label{sec:results}
\subsection{Structural properties of \ce{BaTiO3} from electronic structure}\label{sec:structural}
Investigating the phase transitions in \ce{BaTiO3} using MD simulations is challenging due to the small free-energy differences and similar lattice parameters of the \ce{BaTiO3}  phases, so structural features must be accurately described at the electronic structure level. Most functionals, notably PBE, suffer from supertetragonality, i.e. the overestimation of the tetragonality ($c/a$ ratio) and of the spontaneous polarisation in \ce{BaTiO3}.~\cite{gigli2024modeling}
To determine how well DFT functionals describe this material we fully relaxed the four \ce{BaTiO3} polymorphs using PBE, PBEsol and SCAN. The calculated lattice parameters for the cubic and tetragonal phases are listed in Table~\ref{tab:lattice} together with experimental data. Lattice parameters for the orthorhombic and rhombohedral phases are presented in Table~S1.

\begin{table}[h]
\caption{Lattice parameters (\AA) for cubic and tetragonal BaTiO$_3$ from static
DFT relaxations (0~K) with PBE, PBEsol and SCAN, compared with experiment.}
\label{tab:lattice}
\centering
\setlength{\tabcolsep}{3pt}
\begin{tabular}{lcccc}
\toprule
 & Expt. & PBE & PBEsol & SCAN \\
\midrule
Cubic $a$            & 4.012 \cite{kay1949symmetry} & 4.0322 & 3.9831 & 4.0008 \\
Tetragonal $a$       & 3.986 \cite{shirane1957neutron} & 3.9961 & 3.9654 & 3.9821 \\
Tetragonal $c$       & 4.026 \cite{shirane1957neutron} & 4.2217 & 4.0704 & 4.0969 \\
 $c/a$     & 1.010 \cite{shirane1957neutron}& 1.0564 & 1.0265 & 1.0288 \\
\bottomrule
\end{tabular}
\end{table}

These results show that PBE strongly overestimates the tetragonal distortion ($c/a$ = 1.056, against 1.027 for PBEsol and 1.029 for SCAN). PBEsol is the least supertetragonal of the three, but it still underestimates the cubic lattice constant by about 0.7\%. However, these comparisons should be interpreted with caution, as static DFT calculations neglect thermal expansion and zero-point motion.

SCAN gives a cubic lattice constant that is closest to the experimental values but a similar $c/a$ to PBEsol. We used PBEsol because a GGA is much less computationally expensive than a meta-GGA for thousands of AIMD steps. This choice is further supported by Eggestad \emph{et al.} \cite{eggestad2026finite} who reported that PBEsol was more robust than LDA and r$^2$SCAN in on-the-fly machine-learned force-field training for ferroelectric oxides. Furthermore, using PBEsol allows us to compare our results with Gigli’s GAP and Chen’s MACE models. \cite{gigli2022thermodynamics,gigli2024modeling,chen2026long,chen2025high}

\subsection{Model accuracy across effective interaction radius and long-range electrostatics}\label{sec:accuracy}

The ability of the MACE models to accurately predict a set of reference energies, atomic forces and stresses as target properties was assessed by computing the MAE (Table~\ref{tab:mae}). Energy and stress errors are $\leq$ 0.1 meV/atom and $\approx$ 0.5 meV/\AA$^3$ for all models except for the model with an effective interaction radius of 4.5 \AA~ that does not include the LES. Parity plots for the resulting ML model predictions are shown in Fig.~S1.

Forces govern MD stability and enter directly into the polarisation response so the force errors are the most informative metric here. For models with an effective interaction radius of 4.5 \AA, including LES lowers the force error for the $3\times3\times3$ supercells in the test set from 27.4 to 8.7 meV/Å.  For the $4\times4\times4$ supercells in the test set including the LES lowers the force errors from 54.1 to 16.8 meV/Å. For the model with an effective interaction radius of 9 Å, the force errors are about 3 meV/Å ($3^3$) with or without LES.  For the models with an effective interaction radius of 9 Å, adding the LES halves the errors for the $4\times4\times4$ test cells (11.2 to 5.7 meV/Å). However, adding in the LES barely changes the error for the $3\times3\times3$ cells (3.1 to 2.7), which confirms that LES captures the longer-range part of the interactions. 

\begin{table*}[h]
\caption{Test-set mean absolute errors (MAE) on energies, atomic forces and stress for the six MACE models. As discussed in sec.~\ref{sec:mlip}, the majority of models were trained over 300 epochs with a batch size of 12.  The exceptions were the 12~\AA\ models, which were trained for 500 epochs.}
\label{tab:mae}
\centering
\begin{tabular}{lccccc}
\toprule
Model & Energy & Force, $3^3$ test & Force, $4^3$ test
      & Relative force error & Stress \\
      & (meV/atom) & (meV/\AA) & (meV/\AA) & $3^3$ / $4^3$ & (meV/\AA$^3$) \\
\midrule
4.5~\AA, without LES & 0.23 & 27.4 & 54.1 & 6.3\% / 8.7\% & 1.1 / 0.5 \\
4.5~\AA\ + LES       & 0.1&  8.7 & 16.8 & 2.0\% / 2.7\% & 0.5 \\
9~\AA, without LES   & 0.1&  3.1 & 11.2 & 0.7\% / 1.8\% & 0.5 \\
9~\AA\ + LES         & 0.1&  2.7 &  5.7 & 0.6\% / 0.9\% & 0.5 \\
12~\AA, without LES & 0.1& 2.7 & 5.7 & 0.6\% / 0.9\% & 0.5 \\
12~\AA\ + LES & 0.1& 2.9 & 6.1 & 0.7\% / 1.0\% & 0.5 \\
\bottomrule
\end{tabular}
\end{table*}

The test structures in Table \ref{tab:mae} were taken from the same AIMD runs as the training data, so these MAEs measure interpolation accuracy. To further test our models' performance outside the training distribution, we computed the dipole reversal energy. This quantity is defined as the energy difference between the fully aligned $2\times2\times2$ supercell and the same cell with a single Ti displacement reversed (Ref.~\cite{gigli2022thermodynamics}). This test probes the local energy cost of flipping one dipole, which Gigli \emph{et al.} linked to \Tc. Table~\ref{tab:reversal} summarises our calculated dipole-reversal energy compared to other simulations. Five of our MACE models reproduce the reference to within 4 meV (0.4 \%). The shortest-ranged model (effective interaction radius of 4.5 \AA\ without LES)  noticeably overestimates it by $\approx$ 11 meV (+1.2\%) but when the LES is introduced into the model the deviation reduces to −0.3\%. 

Interestingly, Table~\ref{tab:reversal} shows that the SOAP-GAP~\cite{bartok2010gaussian,bartok2013representing} potential trained by Gigli \emph{et al.}~\cite{gigli2022thermodynamics} overestimates the dipole reversal energy by  $\approx$ 18.5\%. Gigli \emph{et al.} noted that this is unsurprising, because calculating this quantity requires extrapolation: no configurations like the one used to calculate this energy difference would appear in an MD simulation. Interestingly, however, when a MACE-LES model with an effective interaction radius of 9 \AA\ is trained on the data that was used to train the GAP model from~\cite{gigli2022thermodynamics_data} MACE gives a dipole reversal energy that is only −0.3 \% off the DFT value. The GAP error therefore stems from the model, and not the data.

\begin{table}[h]
\caption{Dipole-reversal energy $\Delta E$ ($2\times2\times2$ cell, $a = 8$~\AA)
from DFT and ML models (all PBEsol). Errors are relative to VASP;
$^{*}$relative to QE.}
\label{tab:reversal}
\centering
\setlength{\tabcolsep}{4pt}
\begin{tabular}{lcc}
\toprule
Model (PBEsol) & $\Delta E$ (meV) & Error \\
\midrule
DFT, VASP (this work)          & 944.2    & --- \\
DFT, QE~\cite{gigli2022thermodynamics}       & 942.7    & --- \\
SOAP-GAP~\cite{gigli2022thermodynamics}      & 1117     & $+18.5\%^{*}$ \\
MACE, 5 of 6 models            & 940--944 & $\le 0.4\%$ \\
MACE 4.5~\AA, without LES      & 955      & $+1.2\%$ \\
MACE 9~\AA\ + LES$^{\dagger}$  & 940.0    & $-0.3\%^{*}$ \\
\bottomrule
\end{tabular}
\par\smallskip
\raggedright\footnotesize $^{\dagger}$Trained on the data set of Ref.~\cite{gigli2022thermodynamics, gigli2022thermodynamics_data}.
\end{table}

In general, our MACE models reproduce the PBEsol dipole reversal energy accurately (within 1.2\% for shortest range model). Reproducing these energies accurately is important as Gigli \emph{et al.} argued that the Curie temperature and the dipole reversal energy are correlated. 
We note that the reversal energy is nearly the same for all models, while the force errors differ strongly. The reversal test, therefore, does not separate the models.

\subsection{Interplay between effective interaction radius and long-range electrostatics in {\boldmath\Tc}}\label{sec:sixmodels}

\begin{figure}[H]
\centering
\includegraphics[width=16cm]{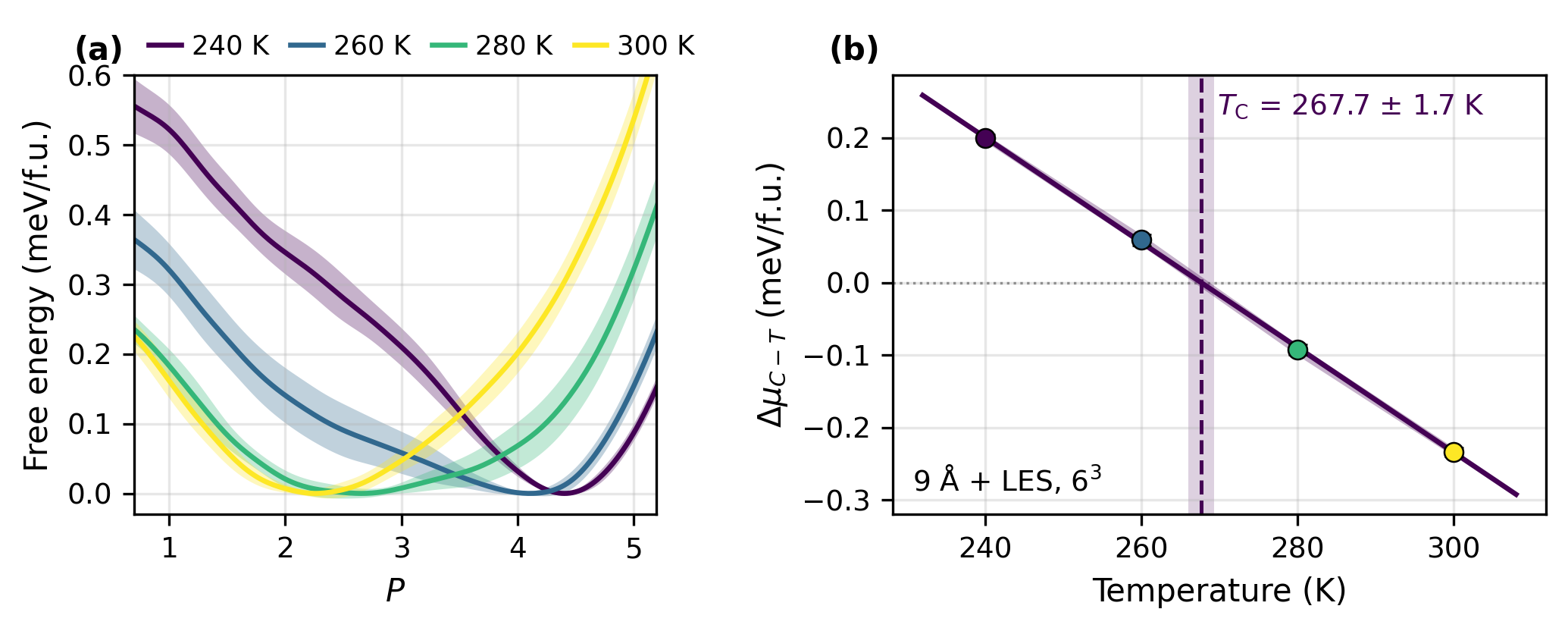}
\caption{(a) Reweighted free energy along the CV for the 9 \AA\ + LES model in the $6\times6\times6$ supercell at 240--300 K. (b) $\Delta\mu_{C-T}(T)$ from the basin populations (colours match the temperatures in (a)); line: linear fit; dashed line and band: \Tc\ $\pm$ error.}
\label{fig:fes666}
\end{figure}

Figure \ref{fig:fes666} illustrates calculated free energy and chemical potential difference using the 9~\AA\ + LES model for a $6\times6\times6$ supercell. The free energy surface has a cubic basin at low CV values and a tetragonal basin at high CV values (Fig. \ref{fig:fes666}~a). From the basin populations we obtain $\Delta\mu(T)$ (Fig. \ref{fig:fes666}~b) and we see that as temperature increases, the cubic basin becomes more stable than the tetragonal basin. \Tc\ is the temperature at which the chemical potential difference between the two phases is zero. Near \Tc~ the $\Delta\mu(T)$ varies linearly (Fig.~\ref{fig:fes666} b), so \Tc\ can be obtained by performing a linear fit (residuals within two standard errors) to the $\Delta\mu(T)$ from the simulations. 

This protocol for finding \Tc\ was employed for every system, including those described in Sec.~\ref{sec:finitesize}. To isolate the roles of the local effective interaction radius and the explicit electrostatics, we performed well-tempered metadynamics simulations in a $6 \times 6 \times 6$ supercell for all six models. The results are summarised in Table~\ref{tab:tc6}.

\begin{table}[H]
\caption{Curie temperatures $T_\mathrm{C}$ (K) for a $6\times6\times6$ supercell obtained using the six MACE models. The LES effect, $\Delta T_\mathrm{C}$, is defined as $ T_\mathrm{C}(\text{with LES})
- T_\mathrm{C}(\text{without LES})$. Uncertainties are the standard deviation
of single-block $T_\mathrm{C}$ over all blocks and replicas
(Sec.~\ref{sec:fes}).}
\label{tab:tc6}
\centering
\setlength{\tabcolsep}{4pt}
\begin{tabular}{lccc}
\toprule
Radius & Without LES & With LES & LES effect \\
\midrule
4.5~\AA & $211.6 \pm 1.3$ & $253.8 \pm 2.7$ & $+42 \pm 3$ \\
9~\AA   & $263.5 \pm 2.2$ & $267.7 \pm 1.7$ & $+4 \pm 3$  \\
12~\AA  & $266.1 \pm 2.7$ & $267.4 \pm 2.2$ & $+1 \pm 3$  \\
\bottomrule
\end{tabular}
\end{table}

Without LES, the shortest-ranged model gives \Tc\ = 211.6 $\pm$ 1.3 K, close to the value Gigli \emph{et al.} obtained at this supercell size with a strictly local model and a different functional r$^2$SCAN ($\approx$220~K, read from Fig. 5 of Ref. \cite{gigli2024modeling}). Adding the LES raises \Tc~by 42 $\pm$ 3 K for 4.5 \AA~, showing that incorporating the LES compensates for the short effective interaction radius. $\Delta\Tc$ from LES decreases as the effective interaction radius grows. In particular, the effect of adding the LES drops to +4 $\pm$ 3 K and +1 $\pm$ 3~K for potentials with effective interaction radii of 9 Å and 12 Å, respectively. In other words, if the effective interaction radius is greater than or equal to 9 \AA\ including the LES does not have a statistically significant effect on the Curie temperature for a system of this size.  

In a $6\times 6\times 6$ supercell, the 9~\AA\ local model gives the same \Tc\ as the 9~\AA\ and 12~\AA\ models with LES. The side length is $\approx$ 24 \AA~, so the largest Ti--Ti separation under periodic boundary conditions is 12 \AA, only slightly beyond 9 \AA. In other words, the box itself strongly restricts the interactions beyond the effective interaction radius. We would also note that all six models reproduce the dipole-reversal energy within 1.2 \%, yet their \Tc\ values, for a $6\times6\times6$ supercell, range from 212 to 268 K, so the reversal energy alone does not determine \Tc. The physical origin of these differences is discussed in Sec.~\ref{sec:frozen}. 





\subsection{The Curie temperature and finite-size effects}\label{sec:finitesize}

\begin{figure}[h]
\centering
\includegraphics[width=17cm]{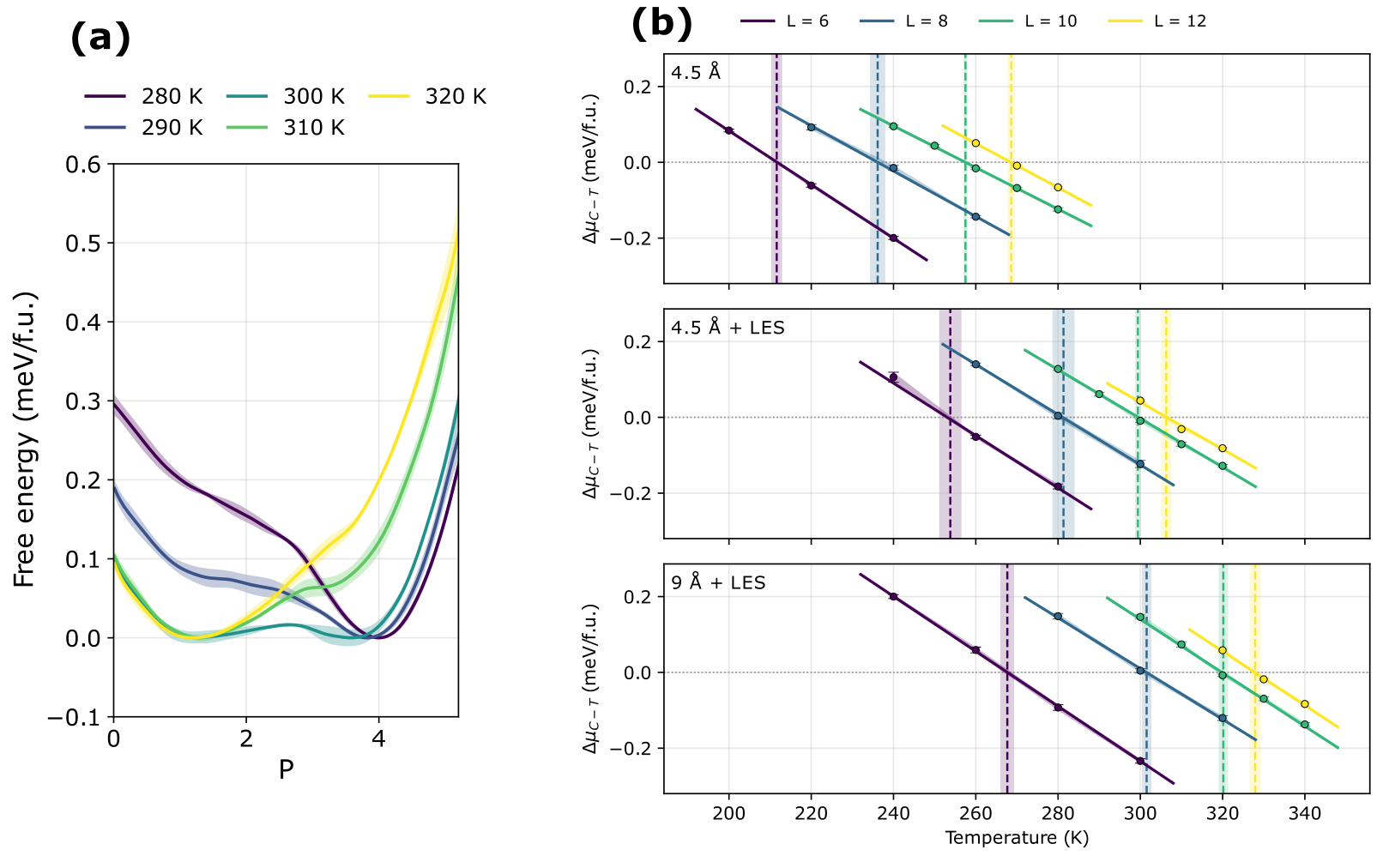}
\caption{(a) Reweighted free energy along the CV for the 4.5~\AA\ + LES model at $L = 10$ (280--320~K). (b) $\Delta\mu_{C-T}(T)$ for the three models and all box sizes. The solid lines are linear fits to the chemical potential differences that were obtained from the metadynamics simulations. The dashed lines and shaded bands then indicate \Tc\ $\pm$ error.}
\label{fig:fes}
\end{figure}

\begin{figure}[h]
\centering
\includegraphics[width=10cm]{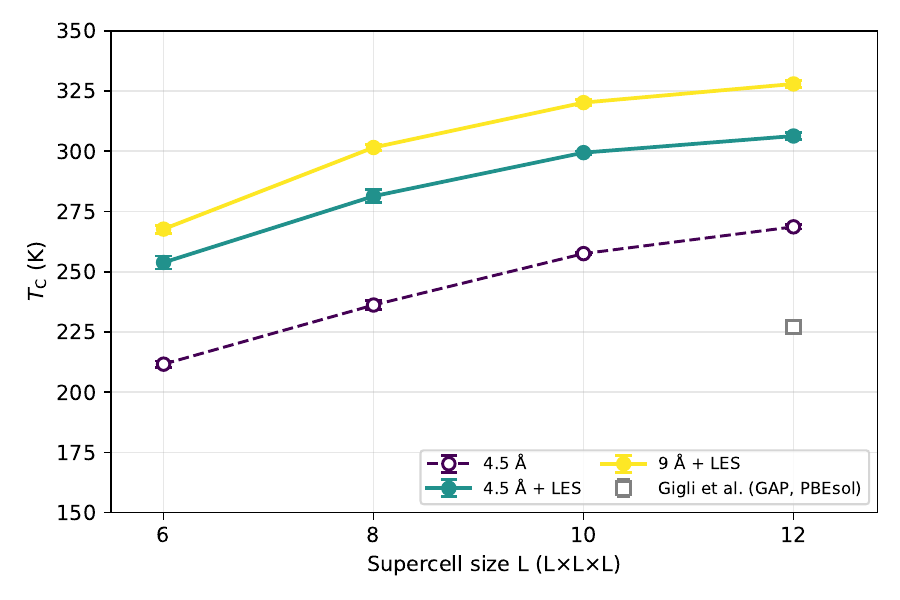}
\caption{\Tc\ as a function of supercell size for the three models. Filled symbols and solid lines: with LES; open symbols and dashed line: without LES. Error bars: standard deviation of single-block \Tc\ (Sec.~\ref{sec:fes}). Grey square: SOAP-GAP (PBEsol) for a $12\times12\times12$ supercell from Ref.~\cite{gigli2024modeling}.}
\label{fig:tc}
\end{figure}

Because calculations performed for a $6\times 6 \times 6$ box underestimated \Tc, we repeated the calculations for supercell sizes up to $12\times12\times12$ for three models (4.5 \AA, 4.5 \AA + LES and 9 \AA + LES). These models were selected as a comparison of the results obtained with them allows us to determine the effect that introducing LES has on a model with short effective interaction radius and the effect that increasing the effective interaction radius has on a model that already has LES. We did not extend the 12 Å models to larger cells as the value of \Tc~ did not change when the effective interaction radius was increased beyond 9 Å in the $6\times6\times6$ supercell.  
Figure~\ref{fig:fes} (a) shows the reweighted free energy along the collective variable at $L =10$ for the 4.5 Å + LES model for $T$ (280–320 K).
Both phases have nearly the same free energy at about 300 K, consistent with \Tc~$\approx$ 299.4 $\pm$  0.7 K. 
As in Fig.~ \ref{fig:fes666}~b, $\Delta\mu(T)$ varies linearly and changes sign at \Tc~. The right panel of figure \ref{fig:fes} demonstrate that the curves shift to higher temperatures as the supercell size increases. The resulting \Tc~ values are listed in Table~S2 and shown in Fig.~\ref{fig:tc}. Moving from a $6\times6\times6$ supercell to a $12\times12\times12$ supercell increases \Tc~ by 57, 52 and 60 K for the 4.5 Å, 4.5 Å + LES and 9 Å + LES models, respectively. Importantly, the rate of change of \Tc\ over this range is not constant. There is a 25–34 K change in \Tc\ as you move from a $6\times6\times6$ supercell to an $8\times8\times8$ supercell.  This decreases to an 18–21 K change when you move from an $8\times8\times8$ supercell to a $10\times10\times10$ supercell and to 6–11 K when the supercell changes from a $10\times10\times10$ to a $12\times12\times12$. \Tc~ is therefore approaching convergence.  Critically, however, when calculations are performed for $6\times6\times6$ supercells, \Tc\ is more than 50 K lower than the value that is obtained for a $12\times12\times12$ supercell. It is important to note that the finite-size effect is similar for all three models (52–60 K). The trends found for the $6\times6\times6$ supercell in Sec.~\ref{sec:sixmodels} would thus appear to hold in larger supercells.

Two earlier MLIP studies of \ce{BaTiO3} used the same functional as we used in this work. 
Gigli \emph{et al.} obtained \Tc~$\approx$ 182 K ($4\times4\times4$ supercell) and $\approx$ 227 K ($12\times12\times12$ supercell) with a PBEsol SOAP-GAP potential.\cite{gigli2022thermodynamics,gigli2024modeling} Our \Tc\ values for the $12\times12\times12$ supercell are thus 42–101 K higher, depending on the model. Chen \emph{et al.}~\cite{chen2026long,chen2025high} computed \Tc\ from the peak of the smoothed derivative of the Ti-displacement angle, based on NpT heating simulations at 2.5~K/ps. They reported that \Tc~ is converged at a value of 290~K for a fine-tuned MACE model and at 297~K if the model includes LES when it is computed for an $8\times8\times8$ supercell. Our \Tc~values still increase by 18–21 K as you move from an $8\times8\times8$ supercell to $10\times10\times10$ supercell and by 6–11 K as the supercell size increases from $10\times10\times10$ to $12\times12\times12$. The uncertainties in our value for \Tc~ are 0.5–2.7 K, so steps of 6–11 K are statistically significant. 

Chen \emph{et al.} reported a lower \Tc\ value ($\approx$250~K) than ours ($\approx$ 267.7~K) for a $6\times6\times6$ supercell. However, heating runs are expected to overestimate \Tc~ because of superheating. Applying our free-energy protocol to their MACE-LES model gives \Tc~$\approx$ 242 K for a $6\times6\times6$ supercell. Our value for the \Tc\ of their model is thus below the value that Chen \emph{et al.} obtained by heating, as expected. 

Doing the metadynamics calculations using Chen \emph{et al.}'s model confirms that any difference in \Tc\ between us and Chen \emph{et al.} is a consequence of differences in the models or their training data. One can begin to understand the origin of these differences by noting that Chen \emph{et al.}'s training set only contains energies and forces for $2\times2\times2$ cells. Furthermore, data on configurations that appear at temperatures ranging from 1 to 4000 K are included in Chen's model. Using this broad temperature range ensures that configurations far above \Tc\ and even configurations from above the melting point are included in their training data. By contrast, our training data includes energies and forces for $3\times3\times3$ and $4\times4\times4$ supercells, which allows longer-wavelength modes to be sampled. Ascribing the precise reasons why differences in the training data (temperature range, supercell size, fine-tuning and DFT settings) affect the final results is impossible.  However, we suspect that Chen's observation that the LES contribution has only a small effect (+7~K) on \Tc\ is a consequence of the relative sizes of their models' effective interaction radius and the supercell sizes that they are studying. We observed that the LES had a similarly small effect when we studied a $6\times6\times6$ supercell using potentials with large effective interaction radii (9--12 \AA). However, when \Tc\ is computed for models with an effective interaction radius of 4.5 \AA~ in a $12\times12\times12$ supercell, including the LES has an effect on \Tc\ that is comparable with the finite size effects. Our models give \Tc\ values of about 270--330 K against the experimental value of 393~K.~\cite{merz1949electric,jona1962ferroelectric}


\subsection{Dipole correlations in the paraelectric (cubic) phase}\label{sec:correlations}

\begin{figure}[h]
\centering
\includegraphics[width=\linewidth]{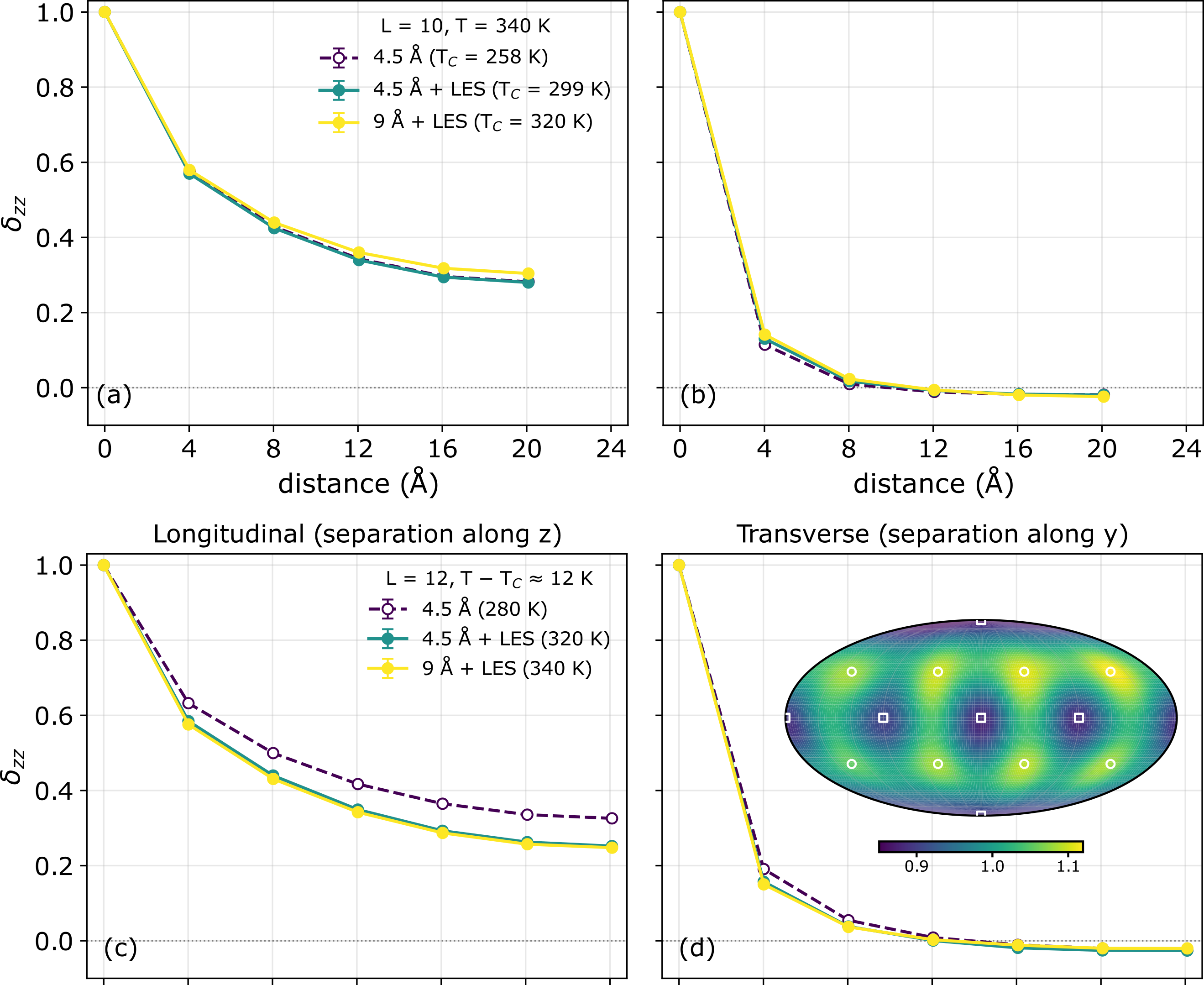}
\caption{Connected dipole correlation $\delta_{zz}(d)$ along the polar axis (left) and perpendicular
  to the polar axis (right). In panels a and b the results are given for a $10\times10\times10$ supercell and correlation functions for the three models were evaluated at 340~K.  Meanwhile, the results in panels c and d are for $12\times12\times12$ supercells and all three correlation functions were evaluated for a temperature that is about the same distance above each model's
  $T_\mathrm{C}$ ($T - T_\mathrm{C} \approx 12$~K). The inset in panel d shows the distribution of local dipole directions in the cubic basin (9~\AA + LES, $12\times12\times12$ supercell, 340 K), with the net polarisation of each frame subtracted as for the connected correlation, relative to an isotropic distribution. The circles indicate the $\langle 111\rangle$ directions and the squares indicate the $\langle 100\rangle$ directions.}
\label{fig:corr}
\end{figure}

Despite the absence of macroscopic spontaneous polarisation in the cubic phase, local polar distortions persist due to the displacement of the Ti ions relative to their surrounding oxygen octahedra.~\cite{comes1968chain,comes1970linear,stern2004character} The distribution of local dipoles obtained from metadynamics simulations at 340~K in a $12\times12\times12$ supercell (inset of Fig.~\ref{fig:corr}d) reveals that these Ti displacements are aligned with the eight symmetry-equivalent $\langle 111 \rangle$ directions. Figure~\ref{fig:corr}d also shows that when the system is in the cubic phase displacements along all 8 of these directions are equally likely, which is why the structure has a high symmetry. The transition to the lower symmetry tetragonal structure occurs because correlations in the directions of these displacements develop at lower temperatures.

Gigli \emph{et al.} reported strongly anisotropic, needle-like dipole correlations, even with a short-ranged potential \cite{gigli2022thermodynamics,gigli2024modeling} and argued that these correlations between the directions of these local dipoles were the origin of the finite size effects on \Tc~ that they observed. To investigate whether the representation of interatomic interactions influences the local polar structure of the paraelectric phase, we computed the corresponding correlation functions for the models in Sec.~\ref{sec:finitesize}.


Figure~\ref{fig:corr} shows the connected correlation, in which the box-averaged dipole of each frame is subtracted. The correlation as defined by Gigli \emph{et al.} (raw) is compared with it in the supporting information. See Sec.~\ref{sec:dipcorr} for details. The correlation of dipole directions between two Ti at distance d is evaluated along z (longitudinal, parallel to the dipole component) and along y (transverse). Correlations were computed from reweighted metadynamics frames at temperatures above the \Tc~for each model and supercell size (Sec.~\ref{sec:dipcorr}).  Figures~\ref{fig:corr}a and \ref{fig:corr}b show that, at the same temperature and supercell size, the three models predict similar correlation functions. The pronounced anisotropy previously reported by Gigli \emph{et al.}~\cite{gigli2024modeling} is reproduced, and neither the effective interaction radius nor the inclusion of explicit long-range electrostatics appears to affect the degree of correlation between dipoles. Two dipoles at a distance $d$ show the same correlation and this correlation does not depend on whether their interaction is direct or indirect.

The three models discussed in the previous section all have different values of \Tc. The correlation functions shown in figures \ref{fig:corr}a and \ref{fig:corr}b for the model with an effective interaction radius of 4.5~\AA\ are thus shown at a state point that is further into the cubic region of the phase diagram than the correlation function that is shown for the model with a 9~\AA\ effective interaction radius. Figures \ref{fig:corr}c and \ref{fig:corr}d thus show the correlation functions for equal T − \Tc\ values in the $12\times12\times12$ supercell for the three models. The stronger correlations that are observed for models where the interaction is short ranged are indicative of fact that the transition to the cubic phase takes place at lower temperature in these models.
   

In the supporting information we examine how these correlations depend on supercell size, effective interaction radius and explicit long-range electrostatics. The key finding is that the 
models all agree on the local physics of the disordered phase.  The difference between them is in how strongly they stabilise the polarised phase. In other words, introducing long-range electrostatics and or a longer effective interaction radius affects \Tc~ by shifting the free-energy balance between the cubic and tetragonal phases, rather than by modifying the local dipole correlations in the cubic phase.

\subsection{Transverse versus longitudinal polarisation patterns}\label{sec:frozen}
The previous sections showed that incorporating LES in a model that has a 9~\AA\ effective interaction radius has little effect on \Tc\ for a $6\times6\times6$ supercell. To understand the reasons for this and to assess the ability of the models to capture long-range electrostatics, we used frozen polarisation patterns. These static configurations provide a controlled means of investigating the influence of the effective interaction radius and of long-range electrostatics. 

\begin{figure}[h]
\centering
\includegraphics[width=15cm]{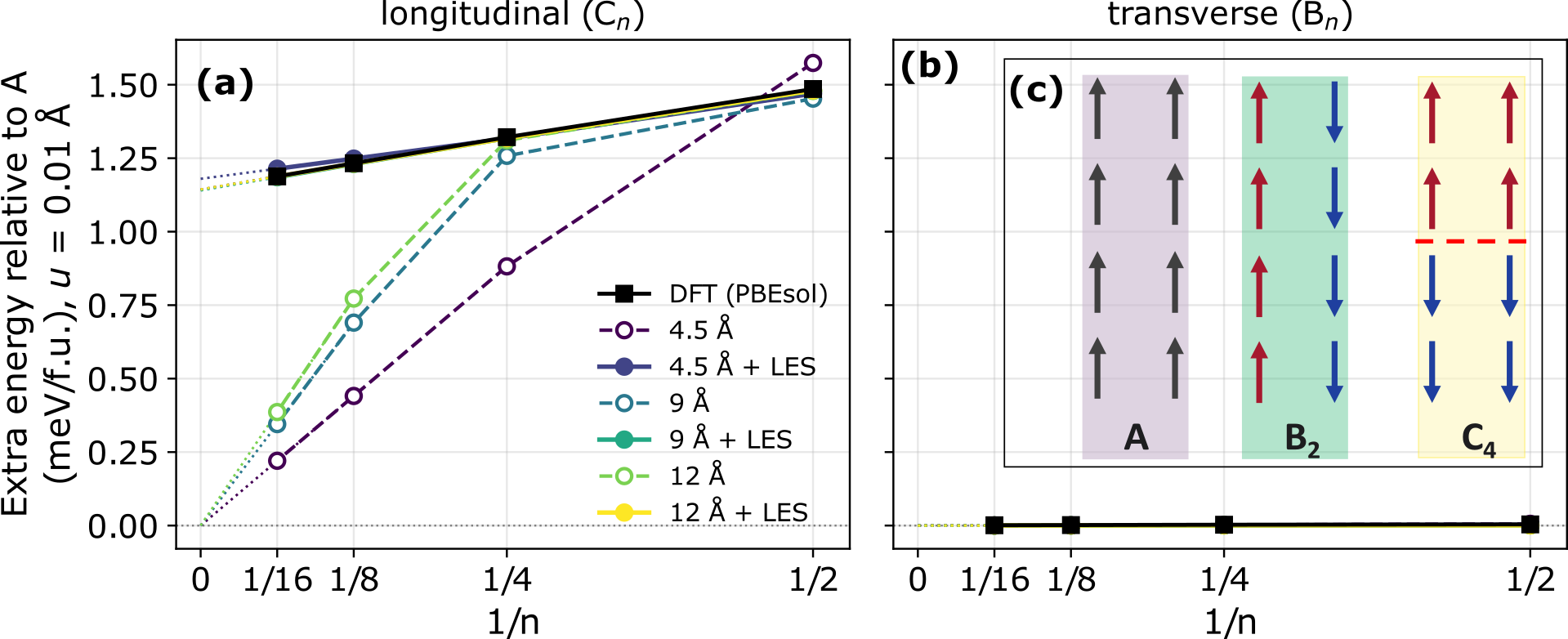}
\caption{Energy difference relative to A= uniform displacement per formula unit for (a) longitudinal C$_n$ and (b) transverse B$_n$  patterns. n is the period in unit cells ($n = 2, 4, 8, 16$; blocks of $n/2$ cells). (c) schematic of one period of each pattern (A, B$_2$, C$_4$). The arrows show the Ti displacement. In panels a and b black shows DFT (PBEsol) results. Open symbols and dashed lines show models without LES. Filled symbols and solid lines show models with LES, which coincide with DFT.}
\label{fig:pattern_energy}
\end{figure}

The tests in this section compare static energies of fixed patterns that are obtained using the MLIPs and DFT, so there is no finite-temperature sampling. We employed three configurations: A = uniform displacements, C$_n=$ a longitudinal wave along the displacement and B$_n =$ a transverse wave perpendicular to it (Sec.~\ref{sec:validation} and Fig.~\ref{fig:pattern_energy}c). Configuration A and the transverse waves (B$_n$) do not generate bound charges. However, the longitudinal waves (C$_n$) generate bound charges at each sign change of P.\cite{zhong1994giant} The longitudinal wave therefore carries an electrostatic energy that stays finite over long periods. Figure~\ref{fig:pattern_energy} shows the energy difference relative to uniform displacement per formula unit for C$_n =$ longitudinal and B$_n =$ transverse waves.

For the longitudinal configuration ($C_n$), the DFT energy difference falls slightly with n and tends to a finite limit of about 1.14 meV/f.u.  All three models with LES closely reproduce the DFT values and reach the same limit. The 9 and 12 \AA\ models are within 0.3 \% and the 4.5 \AA\ models are within 3 \%. 

For models without LES the $C_n$ energy difference undergoes a $1/n$ decay once the block exceeds the model’s effective interaction radius. Consequently, at n = 16 (a 64~\AA\ period and 32~\AA\ blocks) the 4.5, 9 and 12 \AA\ models without the LES recover only about 20, 30 and 30 \% of the DFT value.  Furthermore, as shown in figure S when similar configurations to those shown above are formed by displacing Ti atoms along the $\langle 111\rangle$ directions instead of the $\langle 100\rangle$ the same discrepancies between the energies that are extracted from DFT and the potentials that do not include the electrostatic interaction explicitly are observed.

For the transverse configuration ($B_n$), every model agrees with DFT. The difference is therefore specific to longitudinal (bound-charge) order. A model without LES only sees bound charges if they are within its effective interaction radius, so any interaction between charges that are further apart is lost. A longer effective interaction radius shifts the onset of this decay to longer blocks, but the energy still ultimately goes to zero as $n$ grows. Only the models with LES recover the finite limit. Models without LES will therefore miss this energy at charged domain walls and surfaces,~\cite{yu2025role,sehrawat2026machine} where the polarisation changes along its own direction. In real samples, these bound charges may be partly screened by free carriers, defects such as oxygen vacancies, or surface adsorbates. Incorporating explicit long-range electrostatics is therefore most important where this screening is incomplete and when depolarising fields represent a significant contribution to the energetics.

\section{Conclusion}\label{sec:conclusion}

We employed well-tempered metadynamics to investigate the ferroelectric transition in \ce{BaTiO3} using six MACE models that were trained on PBEsol data. Our results demonstrate that small differences in the energy landscape can shift \Tc\ by tens of Kelvin.  All of our models were trained on the same data but their transition temperature is affected by the effective interaction radius of the model and whether long-range electrostatics are included explicitly. 

The differences in the models that give rise to the differences in the transition temperature are very hard to detect. All of our models accurately reproduce the energies, forces and stresses from DFT and the dipole reversal energies, which suggests that they are getting the short range potential correct. In addition, even short range models are able to reproduce the needle-like correlations between dipoles that appear in the cubic phase and that give rise to the large system-size effects that were observed by Gigli \emph{et al.}~\cite{gigli2024modeling}. The main thing we have found that is not reproduced by models without an explicit description of the electrostatic interaction is the relative energies of the frozen patterns discussed in section \ref{sec:frozen}. In particular, when you have a model with a short effective interaction radius you underestimate the cost that is associated with breaking a chain of  co-parallel dipoles. This observation goes some way to explaining why such models underestimate \Tc. Transitioning from the tetragonal to the cubic phase of the material involves breaking many of these chains of dipoles.  It thus makes sense that when the energetic cost for this process is underestimated the transition occurs at a lower temperature.  

Our results demonstrate that there is enormous value in fitting DFT data using more than one machine learned potential. Adjusting the effective interaction radius of the machine learning potential and testing potentials that include an explicit description of the long range electrostatics against models that only incorporate a local description of the configuration, provides insights into the physics of the interatomic interactions. Our results also demonstrate that these machine learning models should not be used uncritically. Fundamentally we know that the electrostatic interactions between atoms are long ranged. We also know that explicit long-range electrostatics must be included whenever bound charges are not fully screened, for example at charged domain walls, surfaces and interfaces. We thus should not be surprised when the energetics of materials are not captured correctly by models that use a description of local environments around atoms to predict the energies of configurations.

\newpage


\begin{acknowledgements}
The authors acknowledge financial support from the Engineering and Physical Sciences Research Council (EPSRC), part of UK Research and Innovation (UKRI), through the Working with Overseas Scientists funding scheme (OPP280), under grant award number UKRI4248. Access to the computing facilities and support from the Northern Ireland High-Performance Computing (NI-HPC) service funded by EPSRC (EP/T022175), and access to the UK national high-performance computing service, ARCHER2, through the UKCP consortium and funded by EPSRC (EP/X035891/1) are also gratefully acknowledged.

\end{acknowledgements}
\section*{Data Availability Statement}
The data that support the findings of this study are openly available at [link] (released upon publication)

\bibliography{reference}

@article{gigli2024modeling,
  title={Modeling the ferroelectric phase transition in barium titanate with DFT accuracy and converged sampling},
  author={Gigli, Lorenzo and Goscinski, Alexander and Ceriotti, Michele and Tribello, Gareth A},
  journal={Physical Review B},
  volume={110},
  number={2},
  pages={024101},
  year={2024},
  publisher={APS}
}

@misc{gigli2024modeling_data,
  title={{BTO-paper}},
  author={Gigli, Lorenzo and Goscinski, Alexander and Ceriotti, Michele and Tribello, Gareth A.},
  howpublished={Zenodo},
  year={2023},
  doi={10.5281/zenodo.10036256}
}

@article{jinnouchi2019fly,
  title = {On-the-fly machine learning force field generation: Application to melting points},
  author = {Jinnouchi, Ryosuke and Karsai, Ferenc and Kresse, Georg},
  journal = {Phys. Rev. B},
  volume = {100},
  issue = {1},
  pages = {014105},
  numpages = {15},
  year = {2019},
  month = {Jul},
  publisher = {American Physical Society},
  doi = {10.1103/PhysRevB.100.014105},
  url = {https://link.aps.org/doi/10.1103/PhysRevB.100.014105}
}

@article{gigli2022thermodynamics,
  title={Thermodynamics and dielectric response of BaTiO$_3$ by data-driven modeling},
  author={Gigli, Lorenzo and Veit, Max and Kotiuga, Michele and Pizzi, Giovanni and Marzari, Nicola and Ceriotti, Michele},
  journal={npj Computational Materials},
  volume={8},
  number={1},
  pages={209},
  year={2022},
  publisher={Nature Publishing Group UK, London}
}

@misc{gigli2022thermodynamics_data,
  title={Thermodynamics and dielectric response of {BaTiO$_3$} by data-driven modeling},
  author={Gigli, Lorenzo and Veit, Max and Kotiuga, Michele and Pizzi, Giovanni and Marzari, Nicola and Ceriotti, Michele},
  howpublished={Materials Cloud Archive 2022.88},
  year={2022},
  doi={10.24435/materialscloud:9g-k6}
}

@article{eggestad2026finite,
  title={Finite-temperature ferroelectric phase transitions from machine-learned force fields},
  author={Eggestad, Kristoffer and Skogvoll, Ida C and Gullbrekken, {\O}ystein and Williamson, Benjamin AD and Selbach, Sverre M},
  journal={Physical Review Materials},
  volume={10},
  number={3},
  pages={034409},
  year={2026},
  publisher={APS}
}

@article{kay1949symmetry,
  title={XCV. Symmetry changes in barium titanate at low temperatures and their relation to its ferroelectric properties},
  author={Kay, Herbert Frederick and Vousden, PXCV},
  journal={The London, Edinburgh, and Dublin Philosophical Magazine and Journal of Science},
  volume={40},
  number={309},
  pages={1019--1040},
  year={1949},
  publisher={Taylor \& Francis}
}

@article{chen2025high,
  title={High precision machine learning force field development for BaTiO$_3$ phase transitions, amorphous, and liquid structures},
  author={Chen, Po-Yen and Shibata, Kiyou and Mizoguchi, Teruyasu},
  journal={APL Machine Learning},
  volume={3},
  number={3},
  year={2025},
  publisher={AIP Publishing}
}

@article{chen2026long,
  title={Long-range interaction effects on the phase transition, mechanical effect, and electric field response of BaTiO$_3$ by machine learning potentials},
  author={Chen, Po-Yen and Mizoguchi, Teruyasu},
  journal={APL Machine Learning},
  volume={4},
  number={3},
  year={2026},
  publisher={AIP Publishing}
}

@article{comes1968chain,
  title={The chain structure of BaTiO$_3$ and KNbO3},
  author={Comes, R and Lambert, M and Guinier, A},
  journal={Solid State Communications},
  volume={6},
  number={10},
  pages={715--719},
  year={1968},
  publisher={Elsevier}
}

@article{shirane1957neutron,
  title={Neutron diffraction study of orthorhombic BaTi O 3},
  author={Shirane, G and Danner, H and Pepinsky, R},
  journal={Physical Review},
  volume={105},
  number={3},
  pages={856},
  year={1957},
  publisher={APS}
}

@article{scott2007applications,
  title={Applications of modern ferroelectrics},
  author={Scott, James F},
  journal={science},
  volume={315},
  number={5814},
  pages={954--959},
  year={2007},
  publisher={American Association for the Advancement of Science}
}

@article{setter2006ferroelectric,
  title={Ferroelectric thin films: Review of materials, properties, and applications},
  author={Setter, Nava and Damjanovic, D and Eng, L and Fox, G and Gevorgian, Spartak and Hong, S and Kingon, A and Kohlstedt, H and Park, NY and Stephenson, GB and others},
  journal={Journal of applied physics},
  volume={100},
  number={5},
  year={2006},
  publisher={AIP Publishing}
}

@article{muralt2000ferroelectric,
  title={Ferroelectric thin films for micro-sensors and actuators: a review},
  author={Muralt, P},
  journal={Journal of micromechanics and microengineering},
  volume={10},
  number={2},
  pages={136--146},
  year={2000}
}

@book{jona1962ferroelectric,
  title={Ferroelectric crystals},
  author={Jona, Franco and Shirane, Gen},
  journal={(No Title)},
  year={1962}
}

@article{merz1949electric,
  title={The electric and optical behavior of BaTi O 3 single-domain crystals},
  author={Merz, Walter J},
  journal={Physical review},
  volume={76},
  number={8},
  pages={1221},
  year={1949},
  publisher={APS}
}

@article{cohen1990lattice,
  title={Lattice dynamics and origin of ferroelectricity in BaTiO 3: Linearized-augmented-plane-wave total-energy calculations},
  author={Cohen, RE and Krakauer, H},
  journal={Physical Review B},
  volume={42},
  number={10},
  pages={6416},
  year={1990},
  publisher={APS}
}

@article{cohen1992origin,
  title={Origin of ferroelectricity in perovskite oxides},
  author={Cohen, Ronald E},
  journal={Nature},
  volume={358},
  number={6382},
  pages={136--138},
  year={1992},
  publisher={Nature Publishing Group UK, London}
}

@article{ghosez1998ab,
  title={Ab initio phonon dispersion curves and interatomic force constants of barium titanate},
  author={Ghosez, P Sc H and Gonze, Xavier and Michenaud, Jean-Pierre},
  journal={Ferroelectrics},
  volume={206},
  number={1},
  pages={205--217},
  year={1998},
  publisher={Taylor \& Francis}
}

@article{cochran1960crystal,
  title={Crystal stability and the theory of ferroelectricity},
  author={Cochran, W},
  journal={Advances in Physics},
  volume={9},
  number={36},
  pages={387--423},
  year={1960},
  publisher={Taylor \& Francis}
}

@article{zhong1994phase,
  title={Phase transitions in BaTi O 3 from first principles},
  author={Zhong, W and Vanderbilt, David and Rabe, KM},
  journal={Physical Review Letters},
  volume={73},
  number={13},
  pages={1861},
  year={1994},
  publisher={APS}
}

@article{zhong1995first,
  title={First-principles theory of ferroelectric phase transitions for perovskites: The case of BaTiO 3},
  author={Zhong, W and Vanderbilt, David and Rabe, KM},
  journal={Physical Review B},
  volume={52},
  number={9},
  pages={6301},
  year={1995},
  publisher={APS}
}

@article{tinte2003quantitative,
  title={Quantitative analysis of the first-principles effective Hamiltonian approach to ferroelectric perovskites},
  author={Tinte, Silvia and {\'I}{\~n}iguez, Jorge and Rabe, Karin M and Vanderbilt, David},
  journal={Physical Review B},
  volume={67},
  number={6},
  pages={064106},
  year={2003},
  publisher={APS}
}

@article{qi2016atomistic,
  title={Atomistic description for temperature-driven phase transitions in BaTiO 3},
  author={Qi, Yubo and Liu, Shi and Grinberg, Ilya and Rappe, Andrew M},
  journal={Physical Review B},
  volume={94},
  number={13},
  pages={134308},
  year={2016},
  publisher={APS}
}

@article{behler2007generalized,
  title={Generalized neural-network representation of high-dimensional potential-energy surfaces},
  author={Behler, J{\"o}rg and Parrinello, Michele},
  journal={Physical review letters},
  volume={98},
  number={14},
  pages={146401},
  year={2007},
  publisher={APS}
}

@article{bartok2010gaussian,
  title={Gaussian approximation potentials: The accuracy of quantum mechanics, without the electrons},
  author={Bart{\'o}k, Albert P and Payne, Mike C and Kondor, Risi and Cs{\'a}nyi, G{\'a}bor},
  journal={Physical review letters},
  volume={104},
  number={13},
  pages={136403},
  year={2010},
  publisher={APS}
}

@article{bartok2013representing,
  title={On representing chemical environments},
  author={Bart{\'o}k, Albert P and Kondor, Risi and Cs{\'a}nyi, G{\'a}bor},
  journal={Physical Review B—Condensed Matter and Materials Physics},
  volume={87},
  number={18},
  pages={184115},
  year={2013},
  publisher={APS}
}

@article{deringer2019machine,
  title={Machine learning interatomic potentials as emerging tools for materials science},
  author={Deringer, Volker L and Caro, Miguel A and Cs{\'a}nyi, G{\'a}bor},
  journal={Advanced Materials},
  volume={31},
  number={46},
  pages={1902765},
  year={2019},
  publisher={Wiley Online Library}
}

@article{drautz2019atomic,
  title={Atomic cluster expansion for accurate and transferable interatomic potentials},
  author={Drautz, Ralf},
  journal={Physical Review B},
  volume={99},
  number={1},
  pages={014104},
  year={2019},
  publisher={APS}
}

@article{batzner20223,
  title={E (3)-equivariant graph neural networks for data-efficient and accurate interatomic potentials},
  author={Batzner, Simon and Musaelian, Albert and Sun, Lixin and Geiger, Mario and Mailoa, Jonathan P and Kornbluth, Mordechai and Molinari, Nicola and Smidt, Tess E and Kozinsky, Boris},
  journal={Nature communications},
  volume={13},
  number={1},
  pages={2453},
  year={2022},
  publisher={Nature Publishing Group UK, London}
}

@article{jinnouchi2019phase,
  title={Phase transitions of hybrid perovskites simulated by machine-learning force fields trained on the fly with Bayesian inference},
  author={Jinnouchi, Ryosuke and Lahnsteiner, Jonathan and Karsai, Ferenc and Kresse, Georg and Bokdam, Menno},
  journal={Physical review letters},
  volume={122},
  number={22},
  pages={225701},
  year={2019},
  publisher={APS}
}

@article{cheng2025latent,
  title={Latent Ewald summation for machine learning of long-range interactions},
  author={Cheng, Bingqing},
  journal={npj Computational Materials},
  volume={11},
  number={1},
  pages={80},
  year={2025},
  publisher={Nature Publishing Group UK, London}
}

@article{grisafi2019incorporating,
  title={Incorporating long-range physics in atomic-scale machine learning},
  author={Grisafi, Andrea and Ceriotti, Michele},
  journal={The Journal of chemical physics},
  volume={151},
  number={20},
  year={2019},
  publisher={AIP Publishing}
}

@article{ko2021fourth,
  title={A fourth-generation high-dimensional neural network potential with accurate electrostatics including non-local charge transfer},
  author={Ko, Tsz Wai and Finkler, Jonas A and Goedecker, Stefan and Behler, J{\"o}rg},
  journal={Nature communications},
  volume={12},
  number={1},
  pages={398},
  year={2021},
  publisher={Nature Publishing Group UK, London}
}

@article{huguenin2023physics,
  title={Physics-inspired equivariant descriptors of nonbonded interactions},
  author={Huguenin-Dumittan, Kevin K and Loche, Philip and Haoran, Ni and Ceriotti, Michele},
  journal={The Journal of Physical Chemistry Letters},
  volume={14},
  number={43},
  pages={9612},
  year={2023}
}

@article{zhong1994giant,
  title={Giant LO-TO splittings in perovskite ferroelectrics},
  author={Zhong, W and King-Smith, RD and Vanderbilt, David},
  journal={Physical review letters},
  volume={72},
  number={22},
  pages={3618},
  year={1994},
  publisher={APS}
}

@article{comes1970linear,
  title={Linear disorder in crystals (silicon, quartz and ferroelectric perovskites)},
  author={Comes, R and Lambert, M and Guinier, A},
  journal={Acta Crystallographica Section a-Crystal Physics Diffraction Theoretical and General Crystallography},
  pages={244--+},
  year={1970},
  publisher={BLACKWELL MUNKSGAARD, 1 ROSENORNS ALLE, DK-1970 FREDERIKSBERG C, DENMARK}
}

@article{kresse1996efficient,
  title={Efficient iterative schemes for ab initio total-energy calculations using a plane-wave basis set},
  author={Kresse, Georg and Furthm{\"u}ller, J{\"u}rgen},
  journal={Physical review B},
  volume={54},
  number={16},
  pages={11169},
  year={1996},
  publisher={APS}
}

@article{kresse1996efficiency,
  title={Efficiency of ab-initio total energy calculations for metals and semiconductors using a plane-wave basis set},
  author={Kresse, Georg and Furthm{\"u}ller, J{\"u}rgen},
  journal={Computational materials science},
  volume={6},
  number={1},
  pages={15--50},
  year={1996},
  publisher={Elsevier}
}

@article{kresse1993ab,
  title={Ab initio molecular dynamics for liquid metals},
  author={Kresse, Georg and Hafner, J{\"u}rgen},
  journal={Physical review B},
  volume={47},
  number={1},
  pages={558},
  year={1993},
  publisher={APS}
}

@article{perdew2008restoring,
  title={Restoring the density-gradient expansion for exchange in solids and surfaces},
  author={Perdew, John P and Ruzsinszky, Adrienn and Csonka, G{\'a}bor I and Vydrov, Oleg A and Scuseria, Gustavo E and Constantin, Lucian A and Zhou, Xiaolan and Burke, Kieron},
  journal={Physical review letters},
  volume={100},
  number={13},
  pages={136406},
  year={2008},
  publisher={APS}
}

@article{perdew1996generalized,
  title={Generalized gradient approximation made simple},
  author={Perdew, John P and Burke, Kieron and Ernzerhof, Matthias},
  journal={Physical review letters},
  volume={77},
  number={18},
  pages={3865},
  year={1996},
  publisher={APS}
}

@article{sun2015strongly,
  title={Strongly constrained and appropriately normed semilocal density functional},
  author={Sun, Jianwei and Ruzsinszky, Adrienn and Perdew, John P},
  journal={Physical review letters},
  volume={115},
  number={3},
  pages={036402},
  year={2015},
  publisher={APS}
}

@article{furness2020accurate,
  title={Accurate and numerically efficient r2SCAN meta-generalized gradient approximation},
  author={Furness, James W and Kaplan, Aaron D and Ning, Jinliang and Perdew, John P and Sun, Jianwei},
  journal={The journal of physical chemistry letters},
  volume={11},
  number={19},
  pages={8208--8215},
  year={2020},
  publisher={ACS Publications}
}

@article{blochl1994projector,
  title={Projector augmented-wave method},
  author={Bl{\"o}chl, Peter E},
  journal={Physical review B},
  volume={50},
  number={24},
  pages={17953},
  year={1994},
  publisher={APS}
}

@article{kresse1999ultrasoft,
  title={From ultrasoft pseudopotentials to the projector augmented-wave method},
  author={Kresse, Georg and Joubert, Daniel},
  journal={Physical review b},
  volume={59},
  number={3},
  pages={1758},
  year={1999},
  publisher={APS}
}

@article{barducci2008well,
  title={Well-tempered metadynamics: a smoothly converging and tunable free-energy method},
  author={Barducci, Alessandro and Bussi, Giovanni and Parrinello, Michele},
  journal={Physical review letters},
  volume={100},
  number={2},
  pages={020603},
  year={2008},
  publisher={APS}
}

@article{bussi2020using,
  title={Using metadynamics to explore complex free-energy landscapes},
  author={Bussi, Giovanni and Laio, Alessandro},
  journal={Nature Reviews Physics},
  volume={2},
  number={4},
  pages={200--212},
  year={2020},
  publisher={Nature Publishing Group UK, London}
}

@article{giberti2020iterative,
  title={Iterative unbiasing of quasi-equilibrium sampling},
  author={Giberti, Federico and Cheng, Bingqing and Tribello, Gareth Aneurin and Ceriotti, Michele},
  journal={Journal of chemical theory and computation},
  volume={16},
  number={1},
  pages={100--107},
  year={2020},
  publisher={ACS Publications}
}

@article{gasparotto2018recognizing,
  title={Recognizing local and global structural motifs at the atomic scale},
  author={Gasparotto, Piero and Mei{\ss}ner, Robert Horst and Ceriotti, Michele},
  journal={Journal of chemical theory and computation},
  volume={14},
  number={2},
  pages={486--498},
  year={2018},
  publisher={ACS Publications}
}

@article{kapil2019pi,
  title={i-PI 2.0: A universal force engine for advanced molecular simulations},
  author={Kapil, Venkat and Rossi, Mariana and Marsalek, Ondrej and Petraglia, Riccardo and Litman, Yair and Spura, Thomas and Cheng, Bingqing and Cuzzocrea, Alice and Mei{\ss}ner, Robert H and Wilkins, David M and others},
  journal={Computer Physics Communications},
  volume={236},
  pages={214--223},
  year={2019},
  publisher={Elsevier}
}

@article{litman2024pi,
  title={i-PI 3.0: A flexible and efficient framework for advanced atomistic simulations},
  author={Litman, Yair and Kapil, Venkat and Feldman, Yotam MY and Tisi, Davide and Begu{\v{s}}i{\'c}, Tomislav and Fidanyan, Karen and Fraux, Guillaume and Higer, Jacob and Kellner, Matthias and Li, Tao E and others},
  journal={The Journal of chemical physics},
  volume={161},
  number={6},
  year={2024},
  publisher={AIP Publishing}
}

@article{bonomi2009plumed,
  title={PLUMED: A portable plugin for free-energy calculations with molecular dynamics},
  author={Bonomi, Massimiliano and Branduardi, Davide and Bussi, Giovanni and Camilloni, Carlo and Provasi, Davide and Raiteri, Paolo and Donadio, Davide and Marinelli, Fabrizio and Pietrucci, Fabio and Broglia, Ricardo A and others},
  journal={Computer Physics Communications},
  volume={180},
  number={10},
  pages={1961--1972},
  year={2009},
  publisher={Elsevier}
}

@article{tribello2014plumed,
  title={PLUMED 2: New feathers for an old bird},
  author={Tribello, Gareth A and Bonomi, Massimiliano and Branduardi, Davide and Camilloni, Carlo and Bussi, Giovanni},
  journal={Computer physics communications},
  volume={185},
  number={2},
  pages={604--613},
  year={2014},
  publisher={Elsevier}
}

@article{plumed2019promoting,
  title={Promoting transparency and reproducibility in enhanced molecular simulations},
  journal={Nature methods},
  volume={16},
  number={8},
  pages={670--673},
  year={2019},
  publisher={Nature Publishing Group US, New York}
}

@article{bussi2007canonical,
  title={Canonical sampling through velocity rescaling},
  author={Bussi, Giovanni and Donadio, Davide and Parrinello, Michele},
  journal={The Journal of chemical physics},
  volume={126},
  number={1},
  year={2007},
  publisher={AIP Publishing}
}

@article{ceriotti2010colored,
  title={Colored-noise thermostats {\`a} la carte},
  author={Ceriotti, Michele and Bussi, Giovanni and Parrinello, Michele},
  journal={Journal of Chemical Theory and Computation},
  volume={6},
  number={4},
  pages={1170--1180},
  year={2010},
  publisher={ACS Publications}
}

@article{musil2021efficient,
  title={Efficient implementation of atom-density representations},
  author={Musil, F{\'e}lix and Veit, Max and Goscinski, Alexander and Fraux, Guillaume and Willatt, Michael J and Stricker, Markus and Junge, Till and Ceriotti, Michele},
  journal={The Journal of Chemical Physics},
  volume={154},
  number={11},
  year={2021},
  publisher={AIP Publishing}
}

@article{willatt2019atom,
  title={Atom-density representations for machine learning},
  author={Willatt, Michael J and Musil, F{\'e}lix and Ceriotti, Michele},
  journal={The Journal of chemical physics},
  volume={150},
  number={15},
  year={2019},
  publisher={AIP Publishing}
}

@article{bigi2026metatensor,
  title={Metatensor and metatomic: foundational libraries for interoperable atomistic machine learning},
  author={Bigi, Filippo and Abbott, Joseph W and Loche, Philip and Mazitov, Arslan and Tisi, Davide and Langer, Marcel F and Goscinski, Alexander and Pegolo, Paolo and Chong, Sanggyu and Goswami, Rohit and others},
  journal={The Journal of Chemical Physics},
  volume={164},
  number={6},
  year={2026},
  publisher={AIP Publishing}
}

@article{hjorth2017atomic,
  title={The atomic simulation environment—a Python library for working with atoms},
  author={Hjorth Larsen, Ask and J{\o}rgen Mortensen, Jens and Blomqvist, Jakob and Castelli, Ivano E and Christensen, Rune and Du{\l}ak, Marcin and Friis, Jesper and Groves, Michael N and Hammer, Bj{\o}rk and Hargus, Cory and others},
  journal={Journal of Physics: Condensed Matter},
  volume={29},
  number={27},
  pages={273002},
  year={2017},
  publisher={IOP Publishing}
}

@article{acosta2017batio3,
  title={BaTiO3-based piezoelectrics: Fundamentals, current status, and perspectives},
  author={Acosta, Matias and Novak, N and Rojas, V and Patel, S and Vaish, R and Koruza, J and Rossetti Jr, GA and R{\"o}del, JJAP},
  journal={Applied Physics Reviews},
  volume={4},
  number={4},
  pages={041305},
  year={2017},
  publisher={AIP Publishing LLC}
}

@article{jain2022recent,
  title={Recent developments in BaTiO3 based lead-free materials for energy storage applications},
  author={Jain, Aditya and Wang, YG and Shi, LN},
  journal={Journal of Alloys and Compounds},
  volume={928},
  pages={167066},
  year={2022},
  publisher={Elsevier}
}

@article{ghosez1999lattice,
  title={Lattice dynamics of BaTiO 3, PbTiO 3, and PbZrO 3: A comparative first-principles study},
  author={Ghosez, Ph and Cockayne, E and Waghmare, UV and Rabe, KM},
  journal={Physical Review B},
  volume={60},
  number={2},
  pages={836},
  year={1999},
  publisher={APS}
}

@article{vielma2013shell,
  title={Shell model of BaTiO3 derived from ab-initio total energy calculations},
  author={Vielma, Jason M and Schneider, Guenter},
  journal={Journal of Applied Physics},
  volume={114},
  number={17},
  year={2013},
  publisher={AIP Publishing}
}

@article{zhang2023structural,
  title={Structural phase transitions and dielectric properties of BaTi O 3 from a second-principles method},
  author={Zhang, Jingtong and Bastogne, Louis and He, Xu and Tang, Gang and Zhang, Yajun and Ghosez, Philippe and Wang, Jie},
  journal={Physical Review B},
  volume={108},
  number={13},
  pages={134117},
  year={2023},
  publisher={APS}
}

@article{mayer2022improved,
  title={Improved description of the potential energy surface in BaTiO 3 by anharmonic phonon coupling},
  author={Mayer, Florian and Popov, Maxim N and Evans, Donald M and Krohns, Stephan and Deluca, Marco and Spitaler, J{\"u}rgen},
  journal={Physical Review B},
  volume={106},
  number={6},
  pages={064108},
  year={2022},
  publisher={APS}
}

@article{unke2021machine,
  title={Machine learning force fields},
  author={Unke, Oliver T and Chmiela, Stefan and Sauceda, Huziel E and Gastegger, Michael and Poltavsky, Igor and Schutt, Kristof T and Tkatchenko, Alexandre and Muller, Klaus-Robert},
  journal={Chemical reviews},
  volume={121},
  number={16},
  pages={10142--10186},
  year={2021},
  publisher={ACS Publications}
}

@article{batatia2022mace,
  title={MACE: Higher order equivariant message passing neural networks for fast and accurate force fields},
  author={Batatia, Ilyes and Kovacs, David P and Simm, Gregor and Ortner, Christoph and Cs{\'a}nyi, G{\'a}bor},
  journal={Advances in neural information processing systems},
  volume={35},
  pages={11423--11436},
  year={2022}
}

@article{king2025machine,
  title={Machine learning of charges and long-range interactions from energies and forces},
  author={King, Daniel S and Kim, Dongjin and Zhong, Peichen and Cheng, Bingqing},
  journal={Nature Communications},
  volume={16},
  number={1},
  pages={8763},
  year={2025},
  publisher={Nature Publishing Group UK, London}
}

@article{kim2025universal,
  title={A universal augmentation framework for long-range electrostatics in machine learning interatomic potentials},
  author={Kim, Dongjin and Wang, Xiaoyu and Vargas, Santiago and Zhong, Peichen and King, Daniel S and Inizan, Theo Jaffrelot and Cheng, Bingqing},
  journal={Journal of chemical theory and computation},
  volume={21},
  number={24},
  pages={12709},
  year={2025}
}

@article{yu2025role,
  title={Role of long-range dipolar interactions in the simulation of the properties of polar crystals using effective atomic potentials},
  author={Yu, Miao and G{\'o}mez-Ortiz, Fernando and Bastogne, Louis and Zhao, Jin-Zhu and Ghosez, Philippe},
  journal={Physical Review B},
  volume={112},
  number={10},
  pages={104324},
  year={2025},
  publisher={APS}
}

@article{ji2025machine,
  title={Machine-learning interatomic potentials for long-range systems},
  author={Ji, Yajie and Liang, Jiuyang and Xu, Zhenli},
  journal={Physical Review Letters},
  volume={135},
  number={17},
  pages={178001},
  year={2025},
  publisher={APS}
}

@article{stern2004character,
  title={Character of order-disorder and displacive components in barium titanate},
  author={Stern, Edward A},
  journal={Physical review letters},
  volume={93},
  number={3},
  pages={037601},
  year={2004},
  publisher={APS}
}

@article{sehrawat2026machine,
  title={Machine-learning interatomic potential for BaTiO3: phase transitions, domain walls, and grain boundaries},
  author={Sehrawat, Amit and Albe, Karsten and Rohrer, Jochen},
  journal={Journal of Physics: Condensed Matter},
  volume={38},
  number={1},
  pages={015402},
  year={2026},
  publisher={IOP Publishing}
}

\end{document}